# An Integrated Framework for Quantum-Risk Assessment and Automated Migration of Cryptographic Code

Pranshu Agarwal[1]  Aanchal Ladha[1]  Aswani Kumar Cherukuri[1,2,*]

[1]School of Computer Science Engineering and Information Systems

[2]Centre For Artificial Intelligence Research (C-FAIR)

Vellore Institute of Technology, Vellore 632014, India

[*]E-mail: cherukuri@acm.org

**Abstract:**

Large-scale fault-tolerant quantum computers would threaten public-key cryptographic systems based on integer factorisation and discrete logarithms, while Grover’s algorithm would reduce the query complexity of generic exhaustive search against symmetric-key and hash-based constructions. Organisations therefore need to identify cryptographic implementations in software, assess their exposure, and plan migration to suitable post-quantum or stronger configurations. This paper presents PQ-Forge, a Python-oriented prototype that integrates source-code analysis, quantum-risk classification, threat-specific migration, verification, cryptographic bill-of-materials (CBOM) generation, and a continuous-integration (CI) gate. The detector combines abstract-syntax-tree features and manually specified rules with a TF–IDF/SVD representation and logistic-regression model. Detected uses are mapped to four engineering categories: vulnerable to Shor-type attacks, classically deprecated, weakened in the generic Grover query model, and provisionally acceptable under the stated assumptions. The prototype generates a separate migration task for each detected primitive family and applies syntax, rescanning, structural, and sandbox self-tests. Small Qiskit demonstrations of order finding for $N = 15$ and Grover search over 2–10-bit spaces are used to illustrate algorithmic behaviour and sensitivity to a simplified depolarising-noise model; they are not implementations of cryptographic-scale attacks. On a synthetic dataset of 800 entries, the hybrid classifier reports 0.936 accuracy and 0.931 macro-F1, compared with 0.904 and 0.902 for the rule-only configuration. Because the synthetic labels were derived using the rule layer, these figures are a pipeline smoke test and do not establish generalisation to real repositories. In a 70-line demonstration file, nine reported threats were processed by the template migrator and passed the implemented checks. This controlled demonstration establishes end-to-end execution, not general migration correctness. The main contribution is the integration of detection, risk reporting, per-threat migration workflow, verification checks, and CBOM/CI outputs in a single prototype. Evaluation on independently annotated real-world repositories and stronger behavioural and interoperability testing remain necessary before the framework’s practical effectiveness can be established.

## 1. Introduction

Modern secure communications, software updates, and digital signatures rely on cryptographic assumptions including integer factorisation, discrete logarithms, and the computational difficulty of key search. Shor’s algorithm gives a polynomial-time quantum algorithm for integer factorisation and discrete logarithms in the standard asymptotic model [1]. Consequently, sufficiently capable fault-tolerant quantum computers would threaten RSA, finite-field Diffie–Hellman, and elliptic-curve cryptography. Grover’s algorithm provides a quadratic reduction in the query complexity of unstructured search [2]. For an idealised exhaustive search over a 128-bit key space, this changes the query-complexity scale from approximately 2^128 classical trials to approximately 2^64 quantum oracle queries; it does not, by itself, imply an equivalent practical attack cost because implementing the oracle reversibly and executing the required circuit are resource-intensive. Migration planning must also account for the time required to discover and replace deployed cryptography. Mosca’s framework highlights the risk when the confidentiality lifetime of protected data plus the migration interval exceeds the time until a cryptographically relevant quantum computer becomes available [8].

Estimates of the resources required for large-scale factoring depend on the circuit construction, error-correction assumptions, hardware architecture, and target runtime. Beauregard’s construction uses $2n+3$ logical qubits for factoring an n-bit integer under its stated assumptions [16]; this gives 4099 logical qubits for $n = 2048$, but qubit count alone is not a complete resource estimate. Gidney and Ekerå estimated a large physical-qubit requirement for an eight-hour RSA-2048 factoring scenario [7], while a later analysis revised resource estimates under different assumptions [6]. These estimates should be treated as architecture- and assumption-dependent projections, not direct predictions of when such machines will exist. NIST has standardised ML-KEM for key establishment [3], ML-DSA for digital signatures [4], and SLH-DSA as a stateless hash-based signature standard [5]. A practical migration effort must first discover where cryptographic primitives are used and how they support application protocols.

Discovering cryptography in source code is difficult because cryptographic operations may be distributed across modules, wrapped by helper functions, or invoked through library abstractions. Tools such as CryptoGuard [11] and benchmark efforts such as CryptoAPI-Bench [12] address cryptographic API misuse, while empirical evaluations have identified limitations in existing detectors [13]. These studies motivate further work on detection, but their results should not be assumed to transfer directly to Python or to quantum-risk classification. Code representation models such as CodeBERT [9] and GraphCodeBERT [10] offer learned representations of source code. Recent work has also examined the use of large language models for post-quantum code migration [14]. PQ-Forge explores an integrated workflow in which source-code findings inform risk labels, migration tasks, verification checks, and inventory reporting.

This study investigates a Python prototype for identifying cryptographic primitives in source code, assigning an engineering risk category informed by known quantum algorithms and classical cryptographic status, and generating candidate migration actions. The proposed workflow then performs threat-specific transformations and applies a set of automated checks before updating a cryptographic bill of materials and CI status. The quantum-computing component provides small-scale Qiskit demonstrations of order finding and Grover search; it is intended to illustrate the relevant algorithmic principles, not to validate cryptographic-scale attacks. The experiments are executed on classical simulators and do not provide a quantum speed-up.

The objectives of this work are:

- Detect cryptographic primitives in python source code at function and class level. Using a combination of AST rules and a learned model. If unsure, abstain.
- Classify each primitive detected into one of four risk classes based on quantum computing. Provide a NIST aligned replacement for each primitive along with a simple explanation as to why.
- Create one prompt for each threat. This will ensure functions with multiple weak primitives are transformed one at a time. Each transformation will be automatically validated.

The contribution of the work is the integration of several established techniques into a single prototype workflow: AST- and rule-based detection, a learned classification component, per-threat migration tasks, automated checks, and CBOM/CI reporting. Integration is a systems contribution rather than a new detection algorithm or quantum algorithm. The manuscript therefore evaluates the prototype as an end-to-end engineering workflow and treats its current classifier results as preliminary because the available dataset is synthetic. The proposed per-threat decomposition is intended to make migration status traceable when one code unit contains multiple primitive families; it does not yet solve the general problem of safely merging multiple rewritten versions of the same function.

The quantum demonstrations provide illustrative evidence of the behaviour of small Shor order-finding and Grover-search circuits under ideal and simplified noisy simulation. These demonstrations do not validate the four risk categories experimentally, nor do they model the reversible implementation of AES or a hash function as a Grover oracle. The limitations of the work include synthetic dataset, restricted Python coverage, template-based migrator, and simplified noise model. The rest of this paper is structured as follows. Section 2 looks at related work and provides some background information on quantum computing. Section 3 explains how the problem has been formulated and the pipeline, quantum circuits and implementation. Section 4 details the experiments, results and how the classical and quantum costs compare. Section 5 discusses the insights and limitations and finally section 6 concludes

# 2. Background and Related Work

## 2.1 Literature Review

Shor’s algorithm reduces integer factorisation and discrete-logarithm problems to period finding, which can be solved using quantum phase estimation and the quantum Fourier transform [1]. Grover’s algorithm searches an unstructured space of $N$ candidates using $O(\sqrt{N})$ oracle queries, compared with $O(N)$ classical queries in the worst case [2]. These are algorithmic complexity statements. A practical cryptographic attack additionally requires an efficiently implementable reversible oracle, sufficient logical circuit depth, error correction, and a suitable fault-tolerant device. The distinction between query complexity and end-to-end attack resources is important when translating quantum algorithms into migration priorities.

NIST has published FIPS 203 for ML-KEM, a key-encapsulation mechanism [3]; FIPS 204 for ML-DSA, a digital-signature scheme [4]; and FIPS 205 for SLH-DSA, a stateless hash-based digital-signature scheme [5]. These standards address different cryptographic functions and are not interchangeable. ML-KEM is relevant to key establishment and does not directly replace a digital-signature operation or every use of RSA encryption. AES-256 may provide a larger symmetric-key security margin against generic quantum search than AES-128, while hash security depends on the security goal and digest length. Replacing SHA-256 with SHA3-256 at the same digest length does not, by itself, restore the generic preimage security lost under Grover’s query model.

CryptoGuard [11] investigates cryptographic API misuse in Java projects, and CryptoAPI-Bench [12] provides a benchmark for Java cryptographic API misuse detection. Ami et al. [13] evaluate weaknesses in crypto-detector techniques. These works establish relevant precedents, but their language, datasets, labels, and evaluation settings differ from the Python-focused prototype considered here. A direct performance comparison would require a shared benchmark and consistent annotation protocol; no such comparison is claimed in this study.

CodeBERT [9] learns joint representations of programming and natural language, while GraphCodeBERT [10] incorporates data-flow information. Such models are potential encoders for code classification. The experiments reported in this paper, however, use a simpler TF–IDF and singular-value-decomposition representation with logistic regression. A CodeBERT trainer is present in the repository but was not evaluated; accordingly, no performance claim is made for CodeBERT or GraphCodeBERT.

Prior work has empirically examined the use of large language models to migrate code fragments to post-quantum cryptography [14]. The present prototype addresses a complementary systems question: how candidate code regions and cryptographic threats might be identified, separated into migration tasks, checked, and recorded. The reported migration results use an offline template-based migrator, not an evaluated LLM backend. Therefore, the results do not establish the effectiveness, correctness, or security of LLM-generated transformations.

## 2.2 Theoretical Framework

This section provides some basic background on quantum computing that will be useful for understanding circuits in section 3. Additional details can be found in [18] by Nielsen and Chuang. Quantum systems can be represented by unit vectors, known as qubits, of the form $|\psi\rangle = \alpha|0\rangle + \beta|1\rangle$ where $\alpha$ and $\beta$ are complex coefficients such that $|\alpha|^2 + |\beta|^2 = 1$. Therefore an n-qubit register will have $2^n$ coefficients increasing by a factor of 2 in storage and processing complexities on a classical machine. When the qubit register is measured in the computational basis it will produce an associated bit string x with a probability equal to the square of the coefficient (Born rule).

Operations are applied using unitary operators. These are matrices U such that $U\dagger U = I$. Unitaries will maintain the norm of the state and be reversible operations. Some basic gates include the Hadamard gate H for creating a uniform superposition from $|0\rangle$, a Pauli-Xgate for bit-flips, and a controlled NOT (CX) gate for conditioning a target bit-flip on the presence of a 1 on the control bit. Controlled operations on more complex unitarizes are also available and multi-controlled gates can be made from these simpler building blocks. Summing and cancelling of amplitudes (interference) allow probabilities to be boosted for useful answers in an algorithm.

Two additional concepts are required to understand Shor’s algorithm. The quantum Fourier transform will transform the amplitudes into the frequency domain. Quantum phase estimation uses this to find the eigen phase of a unitary. For factoring N, a coprime value a can be chosen as a base. We can then create a unitary U described by the mapping $|x\rangle$ -> $|ax \bmod N\rangle$. This means eigen phases will come in a format of s/r where r is the multiplicative order of a modulo N. By using quantum phase estimation to find the phase value of s/r and applying some continued fraction steps r can be found. If r is even and $a^{r/2} \neq -1 \bmod N$ then $a^{r/2}-1$ and $a^{r/2}+1$ will give non-trivial factors of N using $\gcd(a^{r/2}-1, N)$ and $\gcd(a^{r/2}+1, N)$. For $N = 15$ and $a = 7$ the order is equal to 4 as $7^4 = 2401 = 160 \times 15 + 1$. This means that $7^2 \bmod 15 = 4$. Hence we get $\gcd(3, 15)=3$ and $\gcd(5,15)=5$.

Grover’s algorithm begins with a uniform superposition over $N = 2^n$ candidate states. An oracle changes the phase of the marked state, and the diffusion operator reflects amplitudes about their mean. For one marked item, if $\theta = \arcsin(1/\sqrt{N})$, the probability of measuring the marked state after k iterations is $P(k) = \sin^2((2k + 1)\theta)$. An iteration count near $k = \pi/(4\theta) - 1/2$ maximises the success probability, subject to choosing an integer number of iterations. Thus, the query complexity is $O(\sqrt{N})$, a quadratic improvement over unstructured classical search. This query count is not a runtime estimate: a cryptographic attack must implement the target function as a reversible oracle and execute the resulting circuit with adequate reliability.

There are three sources of error present in actual devices. The first being decoherence where the quantum state is lost to the environment over time. The second type of error thus occurs in imperfect gates. These are generally the worst type of error in two-qubit gates. Finally readout errors can cause the measured bit to flip. A common simple way to model gate errors is with the depolarizing channel, a probabilistic occurrence (p) of transitioning to a completely mixed state. We will use this in section 4.

## 2.3 Gap Analysis

Relative to cryptographic detectors [11–13], this prototype focuses on Python source code and adds an engineering risk mapping informed by quantum algorithms, migration recommendations, per-threat workflow records, and CBOM/CI outputs. The present study does not demonstrate superior detection accuracy because it does not evaluate the system and existing tools on a shared real-world benchmark. The reported synthetic-data experiment is not a substitute for such a comparison.

Considering to LLM-based migration work [14], this prototype focuses on the upstream discovery and tracking workflow: identifying code units, representing individual threats, constructing migration tasks, and recording verification outcomes. The results reported here use an offline template migrator. The LLM backend is not experimentally evaluated, and no conclusion about LLM migration quality is drawn. Compared to code representation models [9], [10], the current evaluation uses TF–IDF and SVD rather than CodeBERT or GraphCodeBERT. The quantum component is deliberately limited to textbook-scale demonstrations. Shor’s and Grover’s algorithms are established results [1], [2], [18]; the contribution here is not a new quantum algorithm. Rather, the demonstrations illustrate the conceptual basis for distinguishing Shor-vulnerable public-key primitives from symmetric and hash constructions whose generic search complexity is affected quadratically.

# 3. Proposed Methodology & System Architecture

## 3.1 Problem Formulation

Let $S$ denote a Python source file and $U(S) = \{u1, \ldots, um\}$ the set of analysed code units, including functions, methods, and selected executable module or class bodies. Let $F$ = {symmetric, AEAD, hash, MAC, signature, key_exchange} denote primitive families and $A$ a set of recognised algorithm identifiers. A detected threat is represented as $t = (f, a, l)$, where $f \in F$ is the primitive family, $a \in A$ is the identified algorithm or construction, and $l$ is an evidence location in the source. The classifier maps a code unit $u$ to a set $T(u)$ of candidate threats. The current implementation reports threats at function or code-unit granularity; it does not claim complete interprocedural data-flow analysis.

A static mapping $\rho$ assigns each recognised algorithm/configuration to one of four engineering categories: Shor-vulnerable, classically deprecated, Grover-weakened under a generic query model, or provisionally acceptable under the assumptions stated in the policy table. This mapping is a policy abstraction and must consider primitive function, key or digest size, mode, and application context; it is not a proof of security. For a code unit $u$ and a threat $t$, the migrator $M$ proposes an updated unit $u'$. The current verifier checks parsing, rescanning, selected structural conditions, and sandbox self-tests. A successful check is therefore evidence that these checks passed, not a proof of semantic equivalence, protocol interoperability, or cryptographic security.

The CI gate checks if all threats have been mitigated. It is defined by a predicate gate $G(S)$ which will pass (return PASS) if all threats with $\rho(a) \in$ {Shor, deprecated} have been

The CI gate is an explicit policy choice. In the current prototype, threats mapped to Shor-vulnerable or classically deprecated categories cause a failing status until addressed; Grover-weakened findings are reported but do not automatically fail the build. This policy is configurable in principle and should be adapted to data lifetime, threat model, regulatory obligations, and organisational risk tolerance. The non-blocking treatment of Grover-weakened findings is not a mathematical consequence of Grover’s algorithm and should not be interpreted as a universal recommendation.

Table 1: Risk Categories, Examples of Primitives & What They Should Be Replaced With

| Risk Category | Example Primitive | Quantum Attack | Replace With |
| --- | --- | --- | --- |
| broken_by_shor | RSA, ECDSA, DH, ECDH, X25519 | Shor (Factoring/Discrete Log) | ML-DSA (Signatures) / ML-KEM (Key Exchange) |
| already_deprecated | MD5, SHA-1, DES, AES-ECB | Already broken classically | SHA3-256 / AES-256-GCM |
| weakened_by_grover | AES-128, SHA-256, HMAC-SHA256 | Grover (quadratic query advantage for generic search) | AES-256-GCM where appropriate; hash/digest choice based on required security strength |
| quantum_safe | AES-256-GCM, SHA3-256 | Only Grover (Margin is sufficient) | No automatic replacement; verify key/digest length, mode, implementation and use context |

Table 1 shows how the quantum aspect of the work ties into the software aspect. The first row is the only category where the underlying maths problem can be solved directly using a quantum algorithm. The third row is where the Grover simulations in Section 4 are applied as there is a square root loss.

## 3.2 Quantum Circuit / Algorithm Design

Architecture of the work is in the form of a pipeline is made up of 7 parts (Figure 1):

1. Parsing the file/folder using Python's ast module. This gives information about the individual units and adds the imports from the file to each unit.
2. Extracting features produces a vector containing 136 values derived from the syntax tree (calls, attributes, constants, key-length literals etc.) and a 96 value TF-IDF and SVD embedding of the tokens in the unit. These two feature vectors are joined together to create a 232 value feature vector.
3. Classification first runs 73 rules. Then the feature vector is passed through the head of the logistic regression family and the algorithm family. The arbiter will allow the rules to win, if there is disagreement between the model and the rules it will return that the unit is disputed. If the confidence level is less than 0.55 or the margin is too low it will return abstain. This results in one threat for each primitive family.
4. Prompt Creation. Creates one prompt per threat. Conditional based on risk label. Adds a line to the prompt named 'FOCUS' with the name of the one primitive to be changed if multiple threats are found.
5. Rewrite. The unit is rewritten. The default backend is a rewrite using a template.
6. Validation. The 4 validation checks in Section 3.1 are run. This can be repeated up to 2 times.
7. Reporting. A CycloneDX style crypto bill of materials is created. One component per threat. A markdown summary of the findings and the decision by the CI gate.

The only information passed to the prompt creation stage is the output of the classifier (orange). This means no further stages have knowledge of the code without any threats. The loop between validation and rewrite ensures that the pipeline is closed. If a validation fails it will perform a second rewrite. If the second rewrite also fails then the threat will be recorded as unverified and the CI gate will remain failed.

The quantum part of the algorithm implements an order finding circuit (Figure 2). This uses 3 counting qubits and a 4 qubit work register (7 total qubits). Hadamard gates are applied to the counting qubits to create a superposition. The work register is initialised to $|1>$ using an X gate. Controlled gates are applied to perform a multiplication of $a^{2\wedge k}$ modulo 15 to the work register. For $N = 15$ this multiplication will always be a fixed permutation of the 4 bits. This can be constructed using swap and X gates so the circuit remains small. If this was for a general modulus then modular arithmetic circuits are required. This is what makes Shor's algorithm difficult at scale. A inverse QFT is performed on the counting register to convert the accumulated phase into a bitstring. Measuring gives us the phase in the form $s/8$. We then perform a continued fraction to find a candidate solution for $r$. We then check that $a^r \equiv 1 \pmod{15}$.

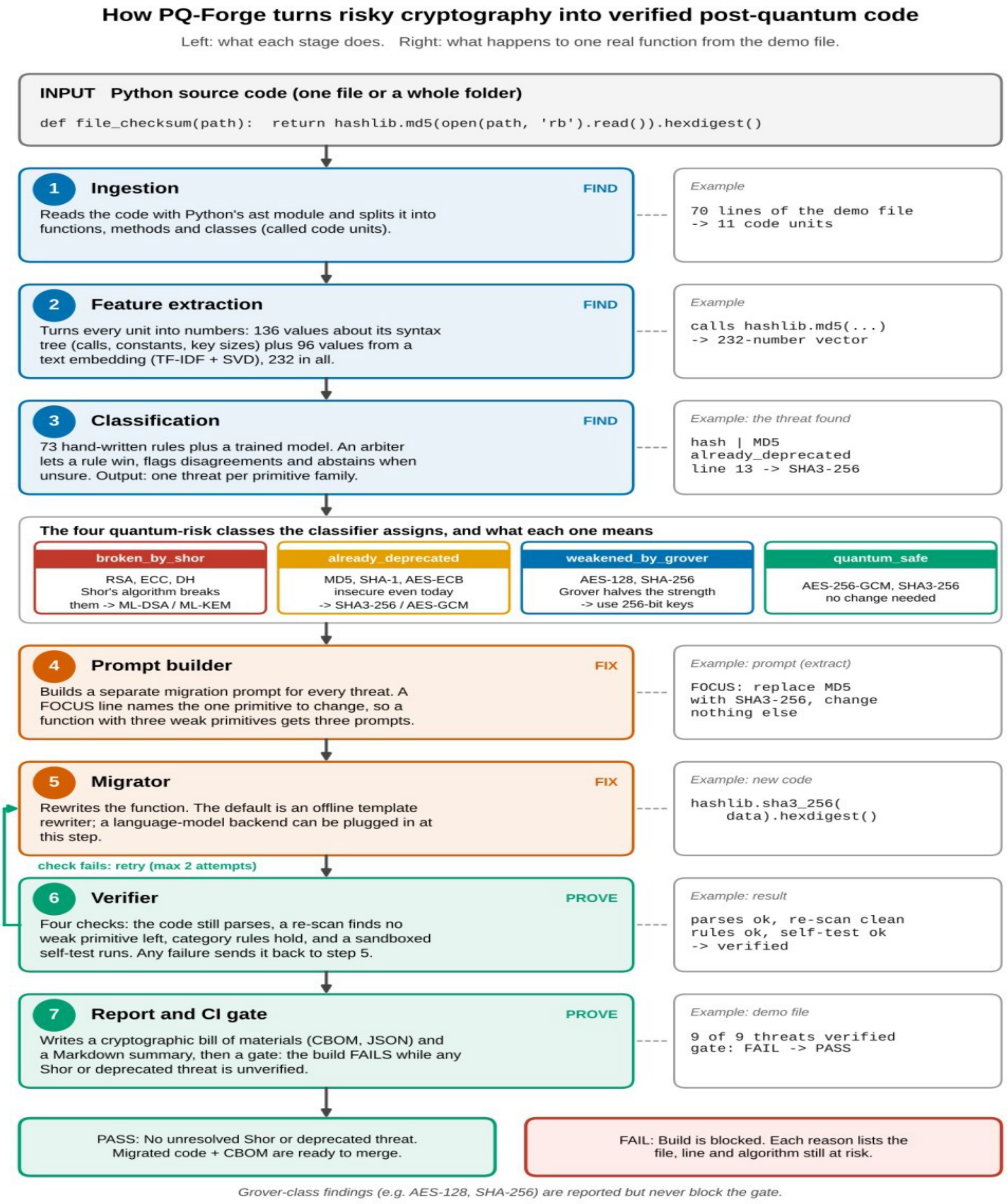

Figure 1. Architecture of the pipeline for CryptoLens/PQ-Forge. The blue boxes represent the detection and rewrite stage. The green boxes represent the validation and reporting stage.

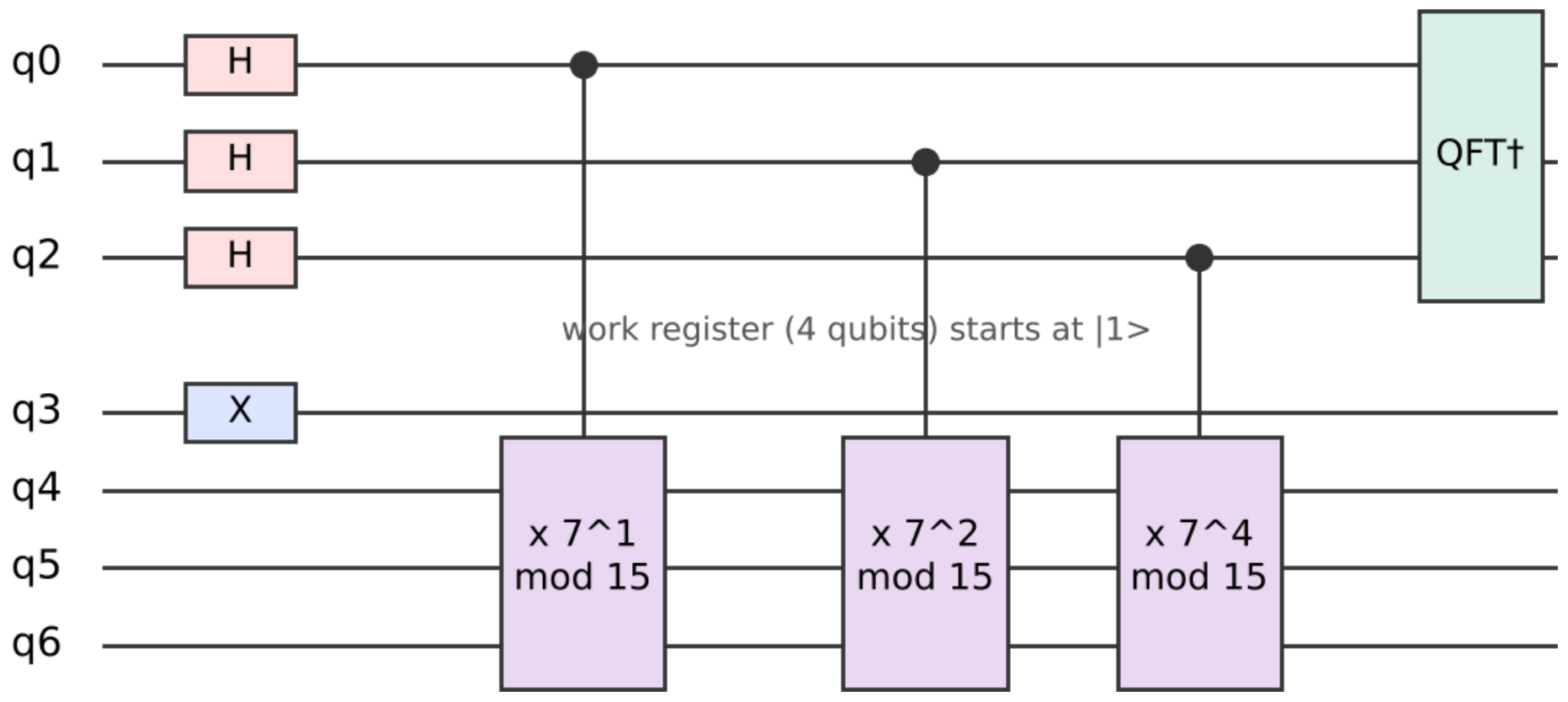

Figure 2. Order finding circuit for N = 15 and a = 7. 3 counting qubits (q0, q1, q2), 4 qubit work register (q3, q4, q5, q6). Controlled gates apply multiplications of 7, $7^2$, $7^4$ modulo 15. Inverse QFT.

This is a schematic of the circuit layout. It is not the actual circuit representation used by Qiskit as this causes long labels to be truncated. The purple blocks are controlled gates. These are a short sequence of swap and X gates on the work register. The green block is the inverse QFT.

The Grover search circuit uses a secret n bit key as the target. All qubits are initialised with Hadamard gates. An oracle is applied to invert the secret state followed by the diffuser. This is repeated (Figure 3). The oracle inverts the sign of the secret state by applying X gates to the qubits with a 0 in the secret. The last qubit is then H'd. A multi-controlled NOT is applied. Finally the X gates are unapplied. The diffuser is the same as the oracle but is applied to the $|00...0>$ state. The diffuser is surrounded by Hadamard gates. This is repeated for an integer number of times equal to $(\pi/4)\sqrt{(2^n)}$. For this toy example the oracle knows the secret. This allows the algorithm to demonstrate the amplitude amplification. However, the oracle does not actually perform any calculations for the cipher/hash.

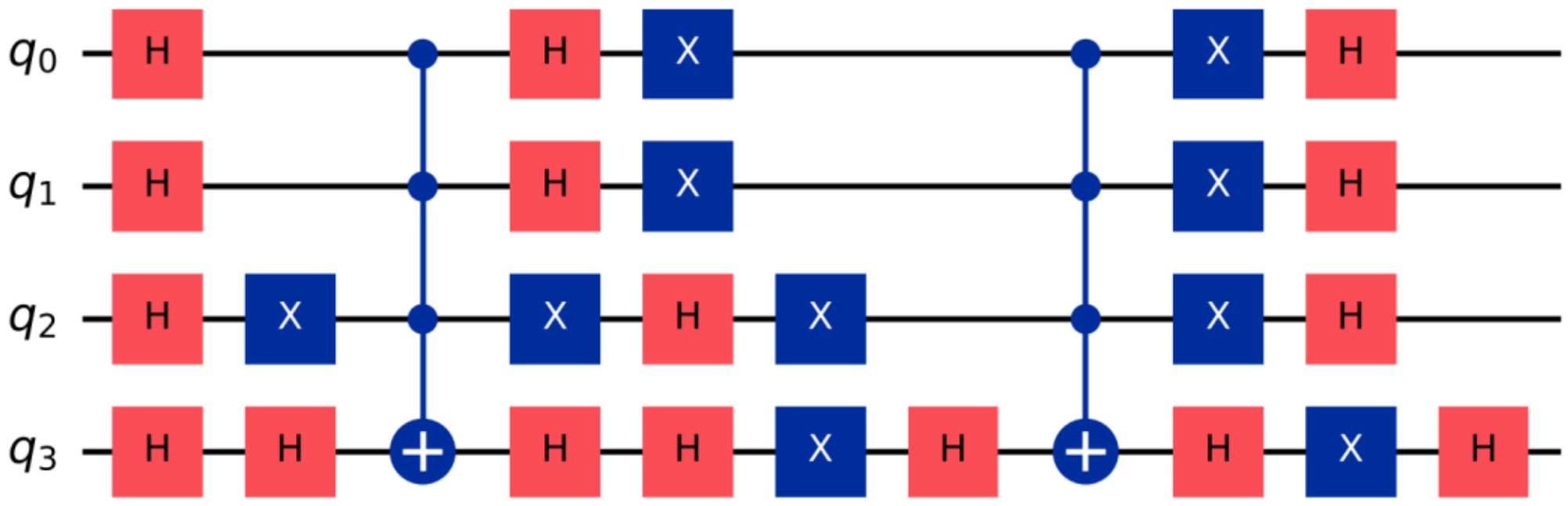

Figure 3. One iteration of the Grover Algorithm for a 4 bit secret (1011). Circuit generated by Qiskit.

The first column of Hadamard gates puts them into superposition. The first multi-controlled gate with surrounding X gates will mark the key 1011. The second set of gates between the later Hadamard gates will cause the amplitudes to be reflected around the mean. Repeating the second and third sets k times will give the success probabilities shown in Section 4.

# 4. Experimental Setup

## 4.1 Experimental Setup

Table 2 outlines the parameters used for every experiment. The classical machine learning and quantum simulations are independent of each other.

Table 2: Parameters used for the experiments

| Experiment | Parameter | Value |
| --- | --- | --- |
| Shor, $N = 15$ | Qubits | 7 (3 counting, 4 work) |
| | Basis a | 2, 4, 7, 8, 11, 13 (coprime with 15) |
| | Ideal Results | Exact probability of each state in state vector |
| | Noisy Results | Aer, 4096 shots, $a = 7$ and $a = 2$ |
| Grover Search | Key length n | 2 to 10 bits (secret = $\lfloor n/2 \rfloor$ ones followed by zeros) |
| | Iterations | $\lfloor (\pi/4)\sqrt{(2^n)} \rfloor$ |
| | Noisy Results | Aer, 4096 shots, $n = 3, 4, 5$ |
| Noise Model | 2-Qubit Error Rate p | 0, 0.001, 0.005, 0.01, 0.02, 0.05 |
| | 1-Qubit Error Rate / Readout | p/10 / p |
| | Seed Values | simulator = 7, transpiler = 1 |
| Transpilation | Basis Gate / Level | cx, rz, sx, x / 1 |
| Optimizer | None (no variational parameters to train) | |
| Classical Search | Key length n | 8, 12, 16, 20 (pre-image SHA-256, linear search) |
| Classifier (Synthetic Data) | Samples | 800 entries + 133 negatives = 933 (839 train, 94 test) |
| Pipeline Demo | Input | demo/teacher_demo.py (70 lines, 10 functions) |

As seen in Table 2, all quantum circuits can be exactly simulated classically due to their small size. There are no optimisers as there are no trainable parameters in either circuit. For the Shor circuit, the circuit is fixed based on the value of ‘a’, and for the Grover circuit it is fixed based on the secret and number of iterations. The depth and number of gates depend on the transpiler. These values can be seen in Section 4.2. By using a large number of shots (4096), the standard error from sampling is at most ~0.008. This means that any differences less than 1 or 2% between adjacent cells should not be considered.

## 4.2 Results & Metrics

The results for the experiments are as follows. The ideal success probability of the Shor circuit should equal the theoretical values, and factor 15 should be found for all valid bases. The success probability for Grover should remain high (close to 1), whilst the number of oracle calls increases with $\sqrt{N}$. The hybrid should have accuracy equal or higher than that of just the rule layer on the synthetic data. All actionable threats in the demonstration file should be migrated and validated. The CI gate should move from FAIL to PASS. The metrics used are success probability, transpilation depth, number of two-qubit gates, execution time, accuracy, macro-F1 and validation rate.

Table 3: Shor order finding for N = 15 with ideal results and transpiler sizes

| Base a | Order r | Qubits | Depth | CX gates | Ideal success |
| --- | --- | --- | --- | --- | --- |
| 2 | 4 | 7 | 735 | 387 | 0.50 |
| 4 | 2 | 7 | 417 | 261 | 0.50 |
| 7 | 4 | 7 | 724 | 373 | 0.50 |
| 8 | 4 | 7 | 729 | 387 | 0.50 |
| 11 | 2 | 7 | 455 | 261 | 0.50 |
| 13 | 4 | 7 | 860 | 401 | 0.50 |

For the tested bases, the ideal simulation reports a success probability of 0.50 under the implementation’s stated success criterion. This value is specific to the three-qubit counting register, the selected bases, and the post-processing rule. For order $r = 4$, the phase outcomes $s/r$ include two values (1/4 and 3/4) that yield the required order through the implemented continued-fraction procedure; other outcomes may not produce usable factors. The result should therefore be understood as a property of this small circuit and its measurement/post-processing configuration, not as a general success probability for Shor’s algorithm. The transpiled depth and CX counts vary with the modular-multiplication permutations for the selected bases.

Table 4: Grover search with n-bit key, success probability, circuit size and execution time.

| n | Number of Keys | Iterations | Success Probability | Circuit Depth | Number of CX Gates | Execution Time (s) |
| --- | --- | --- | --- | --- | --- | --- |
| 2 | 4 | 1 | 1.0000 | 11 | 2 | 0.003 |
| 3 | 8 | 2 | 0.9453 | 55 | 24 | 0.003 |
| 4 | 16 | 3 | 0.9613 | 171 | 84 | 0.012 |
| 5 | 32 | 4 | 0.9992 | 627 | 288 | 0.030 |
| 6 | 64 | 6 | 0.9966 | 1959 | 1008 | 0.101 |
| 7 | 128 | 8 | 0.9956 | 3317 | 1984 | 0.189 |
| 8 | 256 | 12 | 0.9999 | 6917 | 4320 | 0.411 |
| 9 | 512 | 17 | 0.9994 | 13875 | 8568 | 0.972 |
| 10 | 1024 | 25 | 0.9995 | 31053 | 16600 | 1.931 |

As expected, the results have a square root relationship. When increasing the key from 2 to 10 bits the search space increases by a factor of 256. The number of iterations needed for Grover increases from 1 to 25. The success probability remains high, between 0.945 and 1.000. The lowest values are 0.945,$n = 3$ and 0.961,$n = 4$ as the number of iterations (integer) is furthest away from optimal (in terms of proportion). The depth and number of two qubit gates increase rapidly. From 11 and 2 for $n = 2$ to 31053 and 16600 for $n = 10$. This is as each iteration contains a multi-controlled gate which increases in decomposed size as n increases. The execution time also approximately doubles for each additional qubit (0.003s to 1.9s). This is the exponential cost of simulating a quantum state classically. The simulator does not show any improvement.

Table 5: Classification results on held-out test split of synthetic data (94 samples).

| Configuration | Accuracy | Macro-F1 | Abstain Rate |
| --- | --- | --- | --- |
| Rules only | 0.904 | 0.902 | 0.000 |
| Model only (TF-IDF, SVD & Logistic Regression) | 1.000 | 1.000 | — |
| Hybrid (Rules First, Model & Arbiter) | 0.936 | 0.931 | 0.000 |

The hybrid classifier performs better than the rules only (0.936 vs 0.904). The model only classifier receives a score of 1.000 however this should not indicate that it is a good detector. As the synthetic data was created using templates, and the labels for the algorithm head were created using the same rule layer, the model can reproduce the labels with virtually perfect accuracy. However, this is without any understanding of the data that can be applied to real code. As the arbiter prioritises the rules, the hybrid performs worse than the model only. The rules do have their own errors on this data. The weakest class is the combined class (several families in one unit) with an F1 of 0.82. Table 5 should be considered a smoke test as it shows that the training and evaluation code is working. It should not be considered a benchmark against the six labelled repositories and 800-entry dataset in the base paper.

Table 6: End-to-end results on 70-line demonstration file (offline template migrator).

| Configuration | Crypto Units | Threats | Verified | CI Gate | Time (s) |
| --- | --- | --- | --- | --- | --- |
| Model & Rules (Migration) | 9 | 9 | 9/9 | PASS | 0.52 |
| Model & Rules (Scan) | 9 | 9 | 0/9 (Pending) | FAIL (5 reasons) | 0.02 |
| Rules Only (Migration) | 9 | 9 | 9/9 | PASS | 0.44 |
| Rules Only (Scan) | 9 | 9 | 0/9 (Pending) | FAIL (5 reasons) | 0.01 |

## 4.3 Comparison & Discussion

The following discussion distinguishes results that can be traced to committed source code and metrics from results for which the public repository does not currently provide a complete reproduction path. The quantum source module contains ideal statevector demonstrations; it does not itself implement the noisy-simulator and transpilation analyses reported elsewhere in this manuscript.

There are 4 possible outcomes, each with a probability of 0.25. These correspond to phases 0, 1/4, 1/2 and 3/4 of the order $r = 4$. The other 4 outcomes have a probability of 0. This indicates there is constructive and destructive interference. 2 of the 4 outcomes with non-zero probability (phases 1/4 and 3/4) will produce $r = 4$ meaning the factors will be found (3 & 5). This is why the success probability is 0.50 (Table 3).

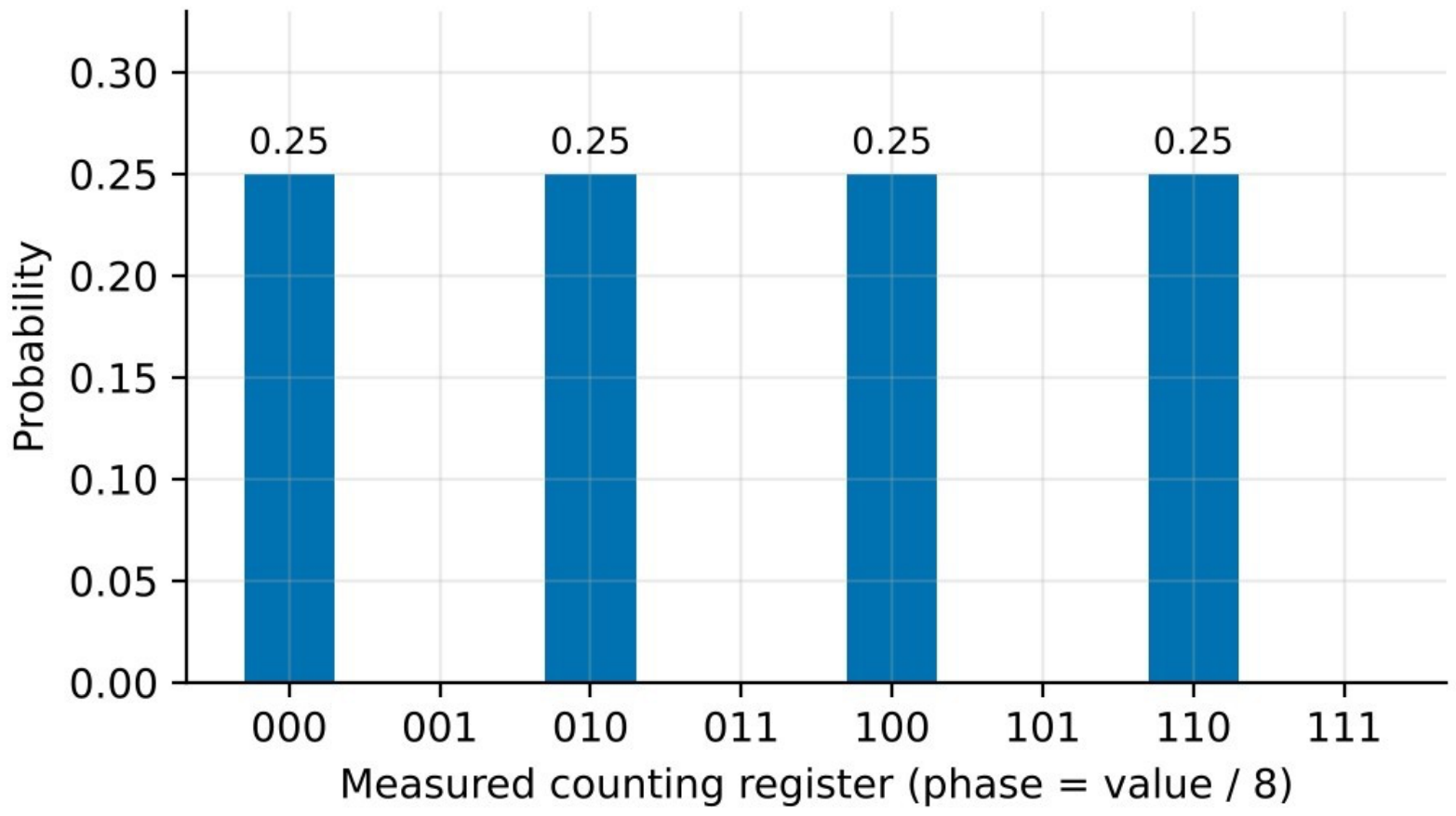

Figure 4: Ideal measurement distribution for counting register, $N = 15$ and $a = 7$.

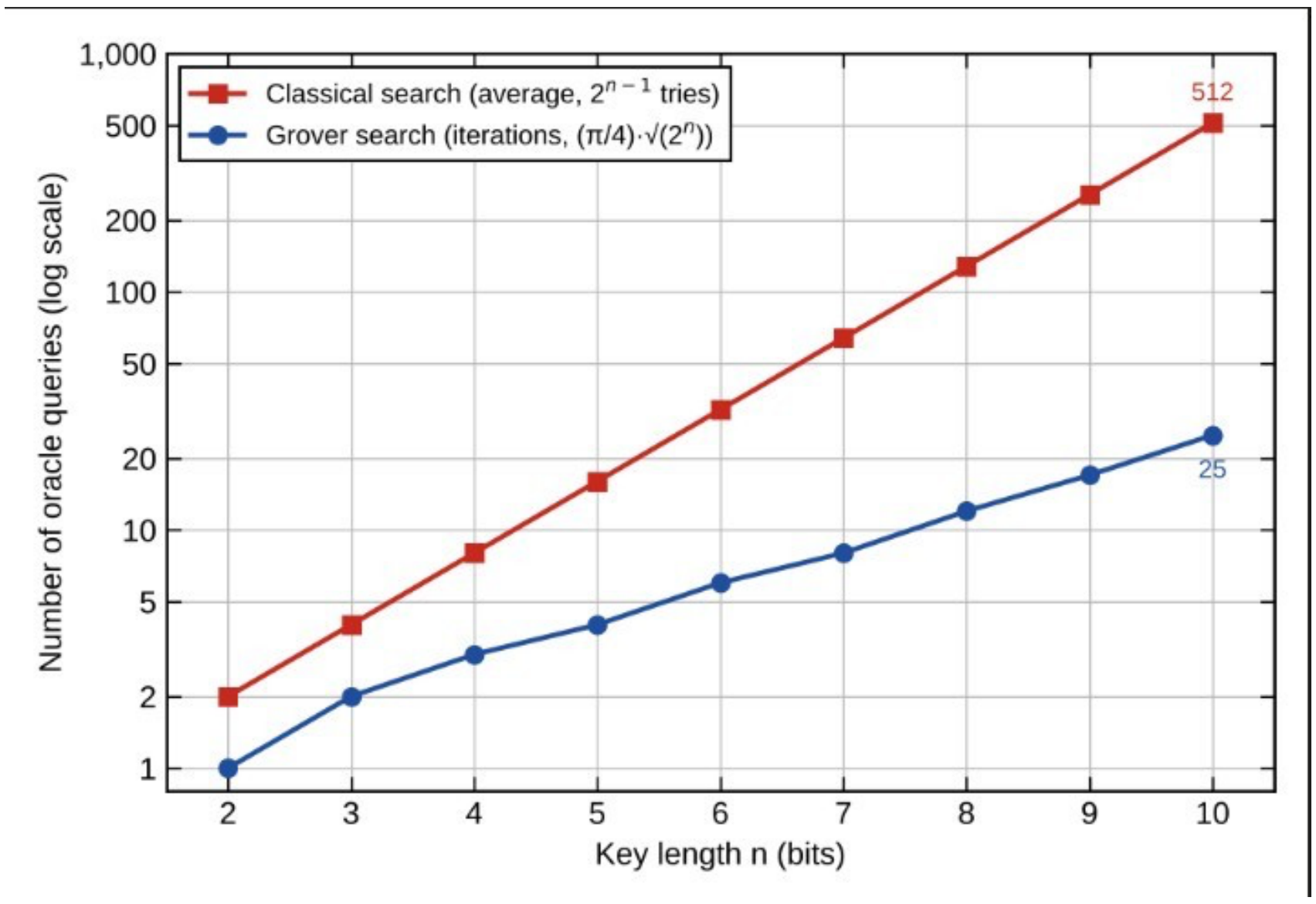

Figure 5: Number of oracle queries required to find n-bit key. Classical ($2^{n-1}$) vs Grover ($\lfloor(\pi/4)\sqrt{(2^n)}\rfloor$). Log scale.

The plotted query counts illustrate the asymptotic difference between classical unstructured search and Grover search. The classical expected query count is approximately $N/2$ for a uniformly located marked item, whereas Grover’s algorithm uses approximately $(\pi/4)\sqrt{N}$ iterations for one marked item. For $n = 10$, the idealised query-count ratio is about twenty. This comparison concerns oracle queries only; it excludes the cost of constructing and executing a reversible cryptographic oracle.

Table 7: Classical linear search for n-bit SHA-256 pre-image. Grover query count.

| n (bits) | Classical (1 random key) | Classical Time | Expected ($2^{n-1}$) | Grover Iterations |
| --- | --- | --- | --- | --- |
| 8 | 117 | 0.0001 | 128 | 12 |
| 12 | 3888 | 0.0024 | 2048 | 50 |
| 16 | 47386 | 0.0285 | 32768 | 201 |
| 20 | 317101 | 0.207 | 524288 | 804 |

The classical search column reports one randomly selected target per key length, so these measured attempt counts are single-trial observations and should not be interpreted as statistical estimates of average search cost. The expected classical count is approximately $2^{(n-1)}$, while the Grover column gives the idealised iteration count for one marked item. The circuits above 10 bits were not simulated. The oracle in these demonstrations marks a known bitstring rather than evaluating a reversible SHA-256 or cipher circuit. Consequently, the reported depth is not an estimate of a practical cryptographic attack circuit.

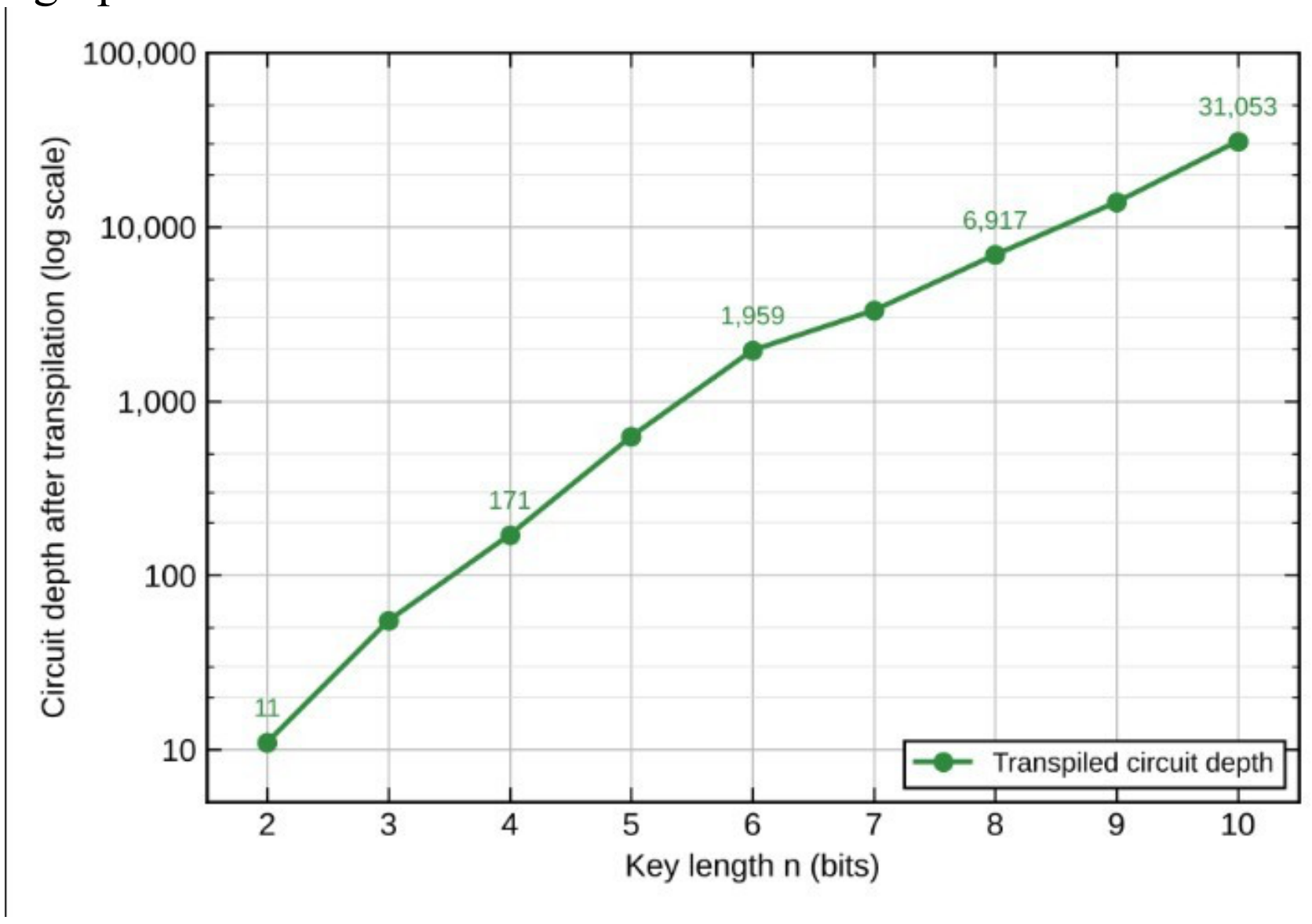

Figure 6: Transpilation depth for Grover search based on key length. Log scale.

The depth increases by ~2 for every additional bit in the key (e.g. 13875 for $n = 9$ to 31053 for $n = 10$). This is due to the increased number of iterations and increased cost of the multi-controlled gate. Combined with Table 4 this means that Grover’s algorithm has fewer queries but much higher circuit depth. The higher the depth the more it will be affected by the noise.

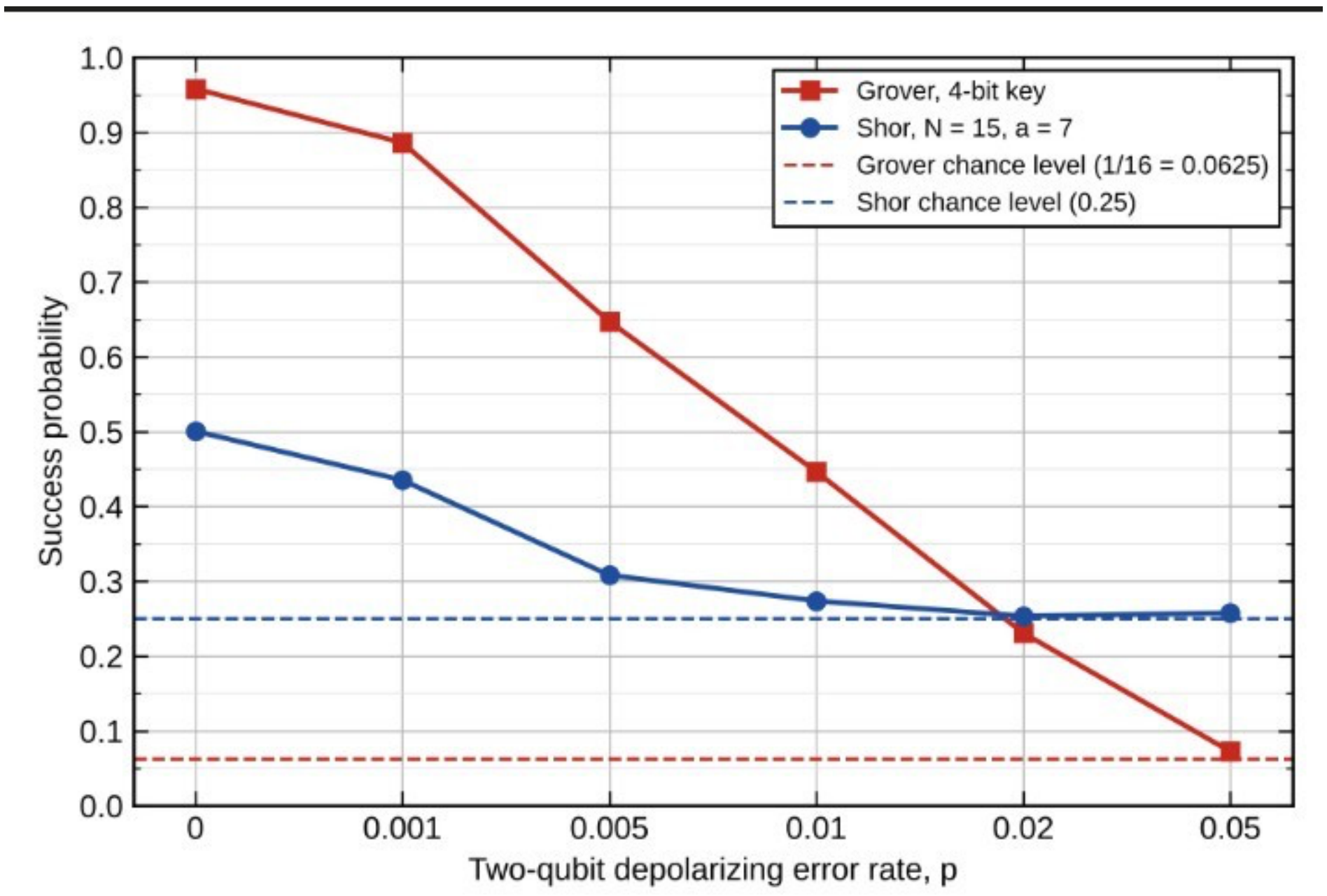

Figure 7: Success probability dependent on 2-qubit depolarising error rate for Shor ($a = 7$), ($a = 2$), and Grover (4-bit key). Dotted lines show chance of success for each task.

Table 8: Success probability for depolarising noise model (4096 shots per point).

| Error Rate p | Shor a = 7 | Shor a = 2 | Grover n = 3 | Grover n = 4 | Grover n = 5 |
| --- | --- | --- | --- | --- | --- |
| 0 | 0.500 | 0.491 | 0.941 | 0.958 | 0.999 |
| 0.001 | 0.435 | 0.443 | 0.915 | 0.886 | 0.758 |
| 0.005 | 0.308 | 0.310 | 0.831 | 0.647 | 0.271 |
| 0.01 | 0.274 | 0.265 | 0.731 | 0.446 | 0.092 |
| 0.02 | 0.253 | 0.254 | 0.571 | 0.231 | 0.037 |
| 0.05 | 0.258 | 0.258 | 0.312 | 0.072 | 0.032 |

Figure 7 and Table 8 show how the measured success probabilities of these particular circuits change under the selected depolarising-noise model. The chance baseline depends on the task and on the success criterion: for the Shor post-processing used here it is 0.25, while uniform random guessing of a single Grover target among 2^n candidates has probability 1/2^n. Under this model, the Shor success rates approach the stated baseline as the two-qubit error parameter increases. Grover circuits with greater depth also show stronger degradation in these experiments. These are simulator-specific observations for the circuits, transpilation settings, noise parameters, and 4096-shot runs reported; they are not calibrated predictions for a particular quantum processor or for cryptographic-scale attacks.

Only the specified gate and readout errors were modelled; a device-calibrated coherence model and a complete fault-tolerant error-correction architecture were not included. The depolarising channel is a simplified abstraction and should not be interpreted as absorbing all decoherence effects in a physically faithful way. The results support a qualitative observation that deeper circuits are more exposed to accumulated noise under this model, but they cannot be extrapolated directly to real devices. In the software experiments, the rule-only and hybrid configurations produced the same result on the hand-constructed demonstration file; this single-file outcome does not establish comparative performance on unseen code.

# 5. Analysis and Discussion

The detector records separate threats by primitive family within a code unit. This is useful for traceability when one function contains, for example, a hash, an encryption mode, and a public-key operation. However, the current template migrator replaces an entire function, and independently generated rewrites are not necessarily composable. The per-threat representation therefore improves reporting granularity but does not yet solve safe multi-threat patch composition.

Shor-type attacks threaten the mathematical assumptions underlying RSA and conventional discrete-logarithm public-key systems, whereas Grover’s algorithm gives a quadratic query advantage for unstructured search. These differences motivate distinct risk categories. The exact remediation priority, however, depends on the algorithm, key or digest size, protocol, data lifetime, and organisational policy. The simulations illustrate algorithmic behaviour but do not experimentally validate the risk mapping or determine CI policy.

The N = 15 demonstration uses seven qubits. The manuscript also reports transpilation depth and CX counts; however, the public quantum_demo.py module inspected for this revision uses Qiskit Statevector and does not contain the transpilation workflow or noise-model implementation needed to regenerate all reported circuit-resource and noisy-simulation tables. The repository structure visible in the public checkout did not expose dedicated scripts for reproducing Tables 3, 4, 7, and 8 or Figures 6 and 7. These results may have been generated using local scripts that were not committed, but they are not independently reproducible from the currently visible repository. They must not be presented as publicly reproducible until the exact scripts, settings, and outputs are supplied.

The prototype supplements rescanning with structural checks and sandbox self-tests. These checks can detect selected failures, but they do not prove behavioural equivalence or cryptographic security. In particular, changing a cryptographic primitive can alter key, ciphertext, signature, nonce, or protocol formats. SHA3-256 is not a drop-in substitute for every SHA-256 use, and ML-KEM/ML-DSA require application- and protocol-level integration rather than a simple function-name substitution.

Quantum demonstrations in this work are restricted to small-scale simulator experiments, including a hard-coded Shor circuit for ($N=15$) that relies on exact statevector probabilities and deterministic pseudo-count generation rather than independently sampled finite-shot measurements, and a Grover implementation that marks a known bitstring rather than using a reversible AES or hash oracle; no quantum hardware was used. The four quantum-risk categories represent an engineering classification based on selected algorithm identifiers and policy rules, rather than a formal security assessment, since actual security also depends on parameters, protocol context, implementation quality, key management and attack objectives. The Grover classification indicates generic query-complexity effects and does not estimate practical attack costs. The classifier was evaluated using a template-generated synthetic dataset, with algorithm labels partly derived from the rule layer, introducing potential circularity, while the demonstration file was hand-constructed and the reported offline migration relied on a template-based migrator. Furthermore, the tool is limited to Python and function-level analysis, and its evaluation does not establish effectiveness across independently selected real-world repositories, other programming languages, dynamically composed applications or production cryptographic protocols. Although the public repository contains the classifier metrics and reports 48 passing tests, these results concern synthetic data and unit- or template-oriented testing, rather than independent real-world benchmarking or proof of behavioural equivalence after migration; the tests were also not independently executed during this audit.

## 6. Conclusions

This paper presented PQ-Forge, a Python-oriented prototype that integrates source-code cryptographic detection, quantum-risk classification, threat-specific migration tasks, automated checks, and CBOM/CI reporting. The public repository includes the detector, training pipeline, synthetic-data generator, template migration and verification components, tests, and small Qiskit demonstrations. The committed metrics report hybrid accuracy of 0.9362 and macro-F1 of 0.9305, compared with 0.9043 and 0.9017 for rules only, on the synthetic stand-in test split. Because the data are template-generated and algorithm labels may be weakly derived from the rule layer, these values are smoke-test results, not evidence of generalisable detection performance. Future work should prioritise the creation of an independently annotated dataset from real Python repositories, with repository-level separation between training and test sets and reporting of per-class precision, recall, F1, confusion matrices, and uncertainty. Further work should compare the current representation with CodeBERT/GraphCodeBERT and evaluate an LLM migration backend using predefined functional, security, and interoperability tests. The migrator should support safe composition of multiple changes, call-graph and data-flow analysis, and stronger behavioural validation. The CBOM output should be checked against the relevant CycloneDX specification and validated with independent tooling. Quantum experiments could be extended with more general modular-arithmetic circuits, repeated trials, confidence intervals, and device-calibrated noise models; any resource estimates for cryptographic-scale attacks should be kept separate from the toy-circuit demonstrations.

## Availability of Code

https://github.com/aanchal0506/cryptolens-pqforge

The above git link contains the pipeline package. The Quantum demonstrations. Experiment and figure scripts. Stand-in data and generator. Tests. Demonstration file.

**AI Usage Statement:** We used Claude (Anthropic) as an AI coding tool. It helped us with creating the pipeline code, web interface, tests and Qiskit demonstrations.

## References

[1] P. W. Shor, “Polynomial-time algorithms for prime factorization and discrete logarithms on a quantum computer,” SIAM J. Comput., vol. 26, no. 5, pp. 1484–1509, 1997.

[2] L. K. Grover, “A fast quantum mechanical algorithm for database search,” in Proc. 28th Annu. ACM Symp. Theory of Computing (STOC), 1996, pp. 212–219.

[3] National Institute of Standards and Technology, “Module-lattice-based key-encapsulation mechanism standard,” FIPS 203, Aug. 2024.

[4] National Institute of Standards and Technology, “Module-lattice-based digital signature standard,” FIPS 204, Aug. 2024.

[5] National Institute of Standards and Technology, “Stateless hash-based digital signature standard,” FIPS 205, Aug. 2024.

[6] C. Gidney, “How to factor 2048 bit RSA integers with less than a million noisy qubits,” arXiv:2505.15917, 2025.

[7] C. Gidney and M. Ekerå, “How to factor 2048 bit RSA integers in 8 hours using 20 million noisy qubits,” Quantum, vol. 5, p. 433, 2021.

[8] M. Mosca, “Cybersecurity in an era with quantum computers: Will we be ready?,” IEEE Security & Privacy, vol. 16, no. 5, pp. 38–41, 2018.

[9] Z. Feng et al., “CodeBERT: A pre-trained model for programming and natural languages,” in Findings of the Association for Computational Linguistics: EMNLP 2020, 2020, pp. 1536–1547.

[10] D. Guo et al., “GraphCodeBERT: Pre-training code representations with data flow,” in Proc. Int. Conf. Learning Representations (ICLR), 2021, arXiv:2009.08366.

[11] S. Rahaman et al., “CryptoGuard: High precision detection of cryptographic vulnerabilities in massive-sized Java projects,” in Proc. ACM SIGSAC Conf. Computer and Communications Security (CCS), 2019.

[12] S. Afrose, S. Rahaman, and D. Yao, “CryptoAPI-Bench: A comprehensive benchmark on Java cryptographic API misuses,” in Proc. IEEE Secure Development Conf. (SecDev), 2019.

[13] A. S. Ami et al., “Why crypto-detectors fail: A systematic evaluation of cryptographic misuse detection techniques,” in Proc. IEEE Symp. Security and Privacy (S&P), 2021, arXiv:2107.07065.

[14] Pallarés de Bonrostro et al., “Empirical evaluation of large language models for migration of code fragments to post-quantum cryptography,” arXiv:2606.07341, 2026.

[15] A. Javadi-Abhari et al., “Quantum computing with Qiskit,” arXiv:2405.08810, 2024.

[16] S. Beauregard, “Circuit for Shor’s algorithm using $2n+3$ qubits,” Quantum Inf. Comput., vol. 3, no. 2, 2003, arXiv:quant-ph/0205095.

[17] F. Pedregosa et al., “Scikit-learn: Machine learning in Python,” J. Mach. Learn. Res., vol. 12,

pp. 2825–2830, 2011.

[18] M. A. Nielsen and I. L. Chuang, Quantum Computation and Quantum Information, 10th anniversary ed. Cambridge, U.K.: Cambridge Univ. Press, 2010.

# Appendix

## Appendix A. Example CBOM component

The following component is the entry produced for the MD5 use in the function file_checksum of the demonstration file after migration. It shows how the risk class, the target, the evidence location and the migration state are recorded for a single threat.

```
{
    "type": "cryptographic-asset", "name":
    "MD5",
    "bom-ref": "demo/teacher_demo.py:file_checksum:11", "cryptoProperties": {
      "assetType": "algorithm", "primitive": "hash",
      "quantumRisk": "already_deprecated", "recommendedTarget":
      "SHA3-256" },
    "evidence": { "unit": "file_checksum", "lines": [11, 13],
      "threatLine": 13 },
    "classification": { "status": "detected", "source":
      "rule+model", "confidence": 1.0 },
    "migration": { "state": "migrated_verified",
      "attempts": 1, "backend": "template" }
}
```